\documentclass[letter]{aa}     

\usepackage{graphicx}
\usepackage{txfonts}
\usepackage{lipsum}
\usepackage{subcaption} 
\usepackage{lscape} 
\usepackage{placeins}
\usepackage{hyperref}
\usepackage{CJKutf8}
\newcommand{\CNnames}[1]{{\begin{CJK}{UTF8}{gbsn}~(#1)~\end{CJK}}}

\begin{document}
   \title{Astrometric binary orbits of blue straggler stars from \emph{Gaia} Data Release\,4}

   \subtitle{}

%

   \author{Haotian Wang\CNnames{王昊天}
          \inst{1}
          \and Kunal Deshmukh
          \inst{1}
          \and Dario J. Fritzewski
          \inst{1}
          \and Jasmine Vrancken
          \inst{1}
          \and Hugues Sana
          \inst{1}
          \and Gang Li\CNnames{李刚}
          \inst{2}
          \and Joris De Ridder
          \inst{1}
          \and Conny Aerts
          \inst{1,3,4}
          }

   \institute{
             Institute of Astronomy, KU Leuven, Celestijnenlaan 200D, 3001 Leuven, Belgium\\
             \email{haotian.wang@kuleuven.be}
             \and Centre for Astrophysics, University of Southern Queensland, Toowoomba, QLD 4350, Australia
            \and Department of Astrophysics, IMAPP, Radboud University Nijmegen, PO Box 9010, 6500 GL Nijmegen, The Netherlands
            \and Max Planck Institut für Astronomie, Königstuhl 17, 69117 Heidelberg, Germany\\
             }

   \date{}

 
  \abstract
   {Blue straggler stars (BSSs) occur above the main-sequence turn-off of their parent stellar populations and are generally understood to be products of binary interactions or stellar mergers. Whether they are in a binary orbit and the properties of the orbit provide important constraints on their progenitor history. However, few orbital properties of BSSs are available.}
   {We aim to construct a catalogue of BSSs in binary orbits using {\it Gaia\/} Data Release 4 (DR4) astrometry, followed by the characterisation and statistical analysis of the orbital properties.} 
   {We analyse \emph{Gaia} epoch astrometry for a sample of 2044 blue straggler candidates and fit Keplerian orbital models to identify and characterise resolved binary systems. We assess the effects of the \emph{Gaia} scanning law and temporal sampling, and perform targeted manual inspections of ambiguous systems. For the retained systems, we examine the distributions of orbital periods, eccentricities, and astrometric orbital parameters.}
   {We present a catalogue of 258 binary BSSs with good astrometric orbital solutions from DR4 having periods longer than 10\,d. Our analysis reveals an orbital period distribution peaking near 
   1000\,d, while the orbital eccentricities cluster around 0.3 with a tail towards higher values. About 15\% of the BSSs in our catalogue occur in a resolved astrometric binary. This is a lower limit given several known biases in the observations.}
   {Our catalogue provides an observational basis for investigating the binary origin of blue stragglers using \emph{Gaia} astrometry. The orbital properties of the retained systems provide a reference for future spectroscopic follow-up and allow for comparisons with theoretical predictions from binary population synthesis and stellar merger models.}

   \keywords{
   Astrometry and celestial mechanics --
   Techniques: high angular resolution --
   Stars: binaries: general --
   Stars: blue stragglers --
   Stars: statistics --
   Stars: evolution
   }
               
\authorrunning{Haotian Wang et al.} 
\titlerunning{Binarity of blue stragglers from {\it Gaia\/} DR4}

   \maketitle
\nolinenumbers
\section{Introduction}
Blue straggler stars (BSSs) are a peculiar population of stars. 
Originally defined as objects occupying the extension of the main sequence beyond the turn-off point of their parent stellar populations \citep{sandage1953}, they come in a variety of flavours \citep[][for an extensive review]{MathieuPols2025}. Their positions in the colour–magnitude diagram (CMD) suggest masses and evolutionary states that are inconsistent with the ages inferred for the surrounding stellar population under the assumption of single-star starburst and standard stellar evolution. BSSs have been identified in both open and globular clusters, as well as in Galactic field populations \citep[e.g.][]{stryker1993, bailyn1995}. Their existence provides compelling evidence that stellar evolution can be substantially modified by interactions between stars, making them important tracers of binary evolution, stellar mergers, and the dynamical histories of stellar systems.

Several formation channels have been proposed to explain the origin of BSSs, including mass transfer in binary systems \citep[e.g.][]{mccrea1964, ivanova2015}, in-spiral mergers in binary or higher-multiplicity systems \citep[e.g.][]{andronov2006, perets2009}, and dynamical collisions of two unbound stars \citep[e.g.][]{hills1976, leonard1989, lombardi2002}.
The orbital properties of BSS binaries offer a means of distinguishing between these formation scenarios. In particular, orbital periods, eccentricities, and companion masses retain information about the evolutionary processes that preceded the formation of the observed BSS. Stable mass transfer can produce relatively wide binaries containing stripped stellar remnants, whereas common-envelope evolution and close-binary interactions can lead to substantial orbital shrinkage or complete absence of a companion due to a previous binary stellar merger. The merger of an inner binary in a hierarchical triple system may instead leave a BSS in a long-period orbit around the surviving tertiary component \citep{perets2009, frost2024}. Consequently, the observed period–eccentricity distribution and the properties of the companions provide important constraints on theoretical models of BSS formation. 

Observational studies of BSS binaries have provided substantial evidence for the importance of binary interactions. In the old open cluster NGC 188, \cite{mathieu2009} reported a binary fraction of approximately 76\% among the observed BSS population, with many systems having orbital periods of the order of 1000\,d. The companion-mass distribution of these long-period binaries was subsequently found to be concentrated around approximately 0.5\,M$_\odot$, providing strong evidence for a mass-transfer origin \citep{geller2011}. These results demonstrate the diagnostic power of orbital measurements for identifying the evolutionary histories of BSSs. However, long-term radial-velocity monitoring of individual clusters is observationally expensive, making it difficult to establish the orbital properties of BSS populations across a broad range of stellar environments.

The \emph{Gaia} mission \citep{gaiacollab2016} offers an opportunity to extend these investigations through high-precision space-based astrometry. By measuring the displacement of the photocentre of an unresolved binary system, \emph{Gaia} can constrain its orbital motion without requiring the detection of spectral lines from both components. Hence, astrometric orbital fitting offers a complementary approach to radial-velocity monitoring for characterising the binary population of BSS candidates. The third \emph{Gaia} data release (\emph{Gaia} DR3; \citealt{gaiacollab2023}) introduced a large catalogue of non-single-star solutions, including astrometric and spectroscopic binaries \citep{halbwachs2023}. 

In this work, we investigate the orbital properties of a sample of intermediate-mass BSS candidates using \emph{Gaia} Data Release 4 
\citep[DR4,][]{Brown2026}, notably the 
epoch astrometry \citep{Hernandez2026}. We construct a catalogue of Keplerian orbital solutions and implement a systematic procedure to assess their reliability, with particular attention to treating period aliases properly in order to avoid ambiguous fits. We test and validate our procedure on the known BSSs in NGC\,188, NGC\,2506 and NGC\,2682. 
Subsequently, we deduce the orbital-period and eccentricity distributions of the confirmed orbital solutions, given the host cluster properties. Our resulting BSS catalogue is intended to provide a homogeneous observational reference for future investigations of BSS binary populations and comparisons with theoretical predictions of binary evolution and stellar mergers.

\section{Sample selection and orbital fitting method}

We assembled 2044 currently known BSSs from 476 clusters and associations based on reliable \emph{Gaia} astrometry measurements and high membership probabilities from a series of literature catalogues (\citealt{jadhav2021, rain2021, li2023, qin2026}). We utilised the \emph{Gaia} DR4 time-domain astrometry data from \citet{Hernandez2026} 
to fit their orbital parameters.

The orbital fitting was conducted using  \texttt{combofit}\footnote{\url{https://www.github.com/hsana/}}, a general-purpose Keplerian orbit fitting tool able to handle various data types, including epoch astrometry from Gaia DR4 (Sana et al.\, in prep.). We start by calculating a single-star model for all targets. This model consists of five astrometric parameters: the positional offsets at the reference epoch, $\Delta\alpha$ and $\Delta\delta$, the parallax $\varpi$, and the proper-motion components, $\mu_{\alpha}$ and $\mu_\delta$, augmented by a Gaussian astrometric jitter term. The Bayesian Information Criterion (BIC) and the residual for this single-star solution were recorded as a reference for orbital fitting. 

\begin{figure}
    \centering
    \includegraphics[width=0.9\linewidth]{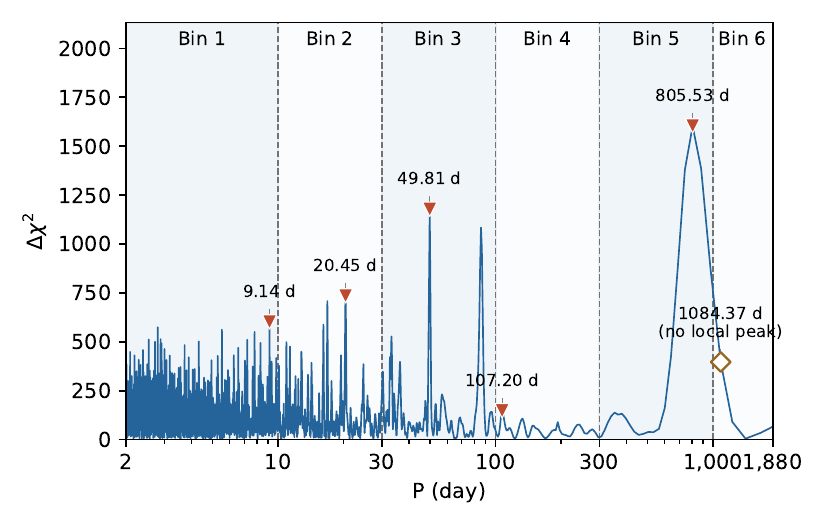}
    \caption{Example periodogram calculated from astrometric measurement of Gaia\,DR4\,5229225285362348544 in open cluster UBC\,274. The dashed line shows the period bins, and markers indicate the periods used for the initial fits. Note that in bin\,6 there is no local peak. The final accepted orbital period originates from the 805\,d peak.}
    \label{fig:periodogram}
\end{figure}

To identify orbital motion, we conducted frequency analysis of the along-scan measurement of each target using the Lomb-Scargle periodogram \citep{lomb1976, scargle1982}, and sliced the periodogram into six period bins, as shown in Fig.~\ref{fig:periodogram}. Such treatment was adopted to avoid selecting alias signal peaks higher than the true signal, especially for long-period systems, which is a known artefact of the scanning law of \emph{Gaia} \citep{El-Badry2024}. Within each bin, the period with the highest amplitude was extracted from the periodogram, and was adopted as the initial estimate of the astrometric orbital period. For each initial bin period, a Keplerian orbital fit was determined, with the following orbital parameters: period $P$, eccentricity $e$, time of periastron passage $T_0$, angular semi-major axis $a_0$, inclination $i$, longitude of ascending node $\Omega$, and argument of periastron $\omega$. For each orbital fit based on the six candidate periods, we selected the one with the lowest Bayesian Information Criterion (BIC) value.
This solution was then compared to the one for a single-star fit. We considered a binary fit to be better than a single-star fit if their BIC values differ by more than 10, $\Delta{\rm BIC}={\rm BIC}_{\rm single}-{\rm BIC}_{\rm binary}>10$, following the established statistical framework by \citet{Kass1995}.

\begin{figure}
    \centering
    \includegraphics[width=0.8\linewidth]{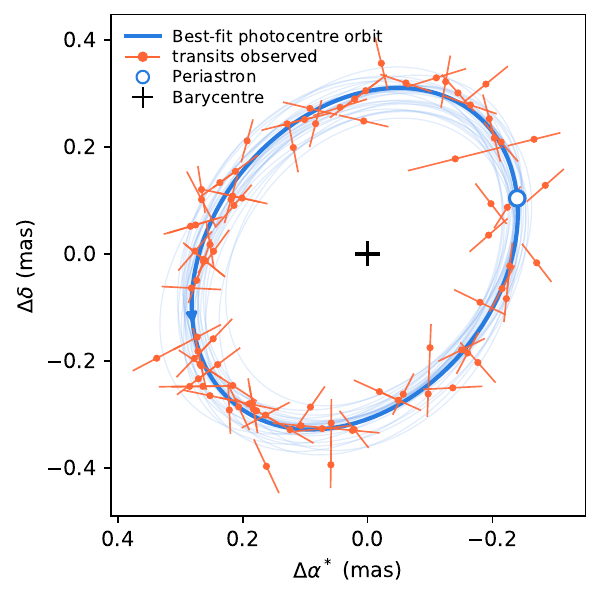}
    \caption{Photocentre orbit of Gaia\,DR4\,5229225285362348544 in open cluster UBC\,274. Orange markers indicate the measurements during transits, and blue lines indicate the best-fit photocentre orbit, with light blue lines indicating posterior draws for uncertainty estimation. The circle and black cross mark the fitted barycentre and the periastron.}
    \label{fig:orbit_example}
\end{figure}

An example of a previously unknown binary BSS is shown in Fig.\,\ref{fig:orbit_example}. 
Given the limitations of the temporal sampling of \emph{Gaia} DR4 astrometry, we conservatively excluded solutions with orbital periods shorter than 10\,d from our statistical analysis (see Fig.\,11 of \citealt{El-Badry2024}). For the successful orbital fits, the associated uncertainty of the model parameters was estimated. A more detailed methodology explanation can be found in Appendix.~\ref{sec:fitting}, which also contains a few more orbital solution figures for low- and high-eccentricity binaries. 

\section{Orbital properties and multiplicity fractions}

\begin{figure}
    \centering
    \includegraphics[width=0.8\linewidth]{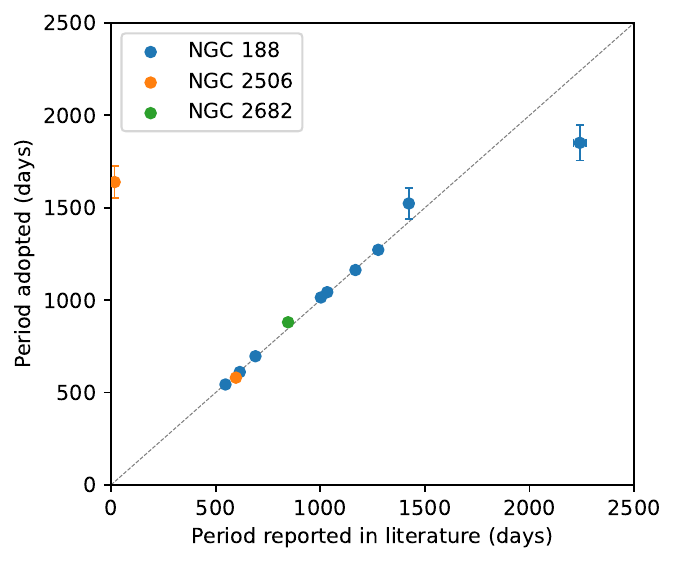}
    \caption{Comparison of orbital periods derived for the overlapping target from this work and from literature work using radial velocity measurements. Different marker colours represent different parent clusters.}
    \label{fig:overlap_target}
\end{figure}

\begin{figure}
    \centering
    \includegraphics[width=0.8\linewidth]{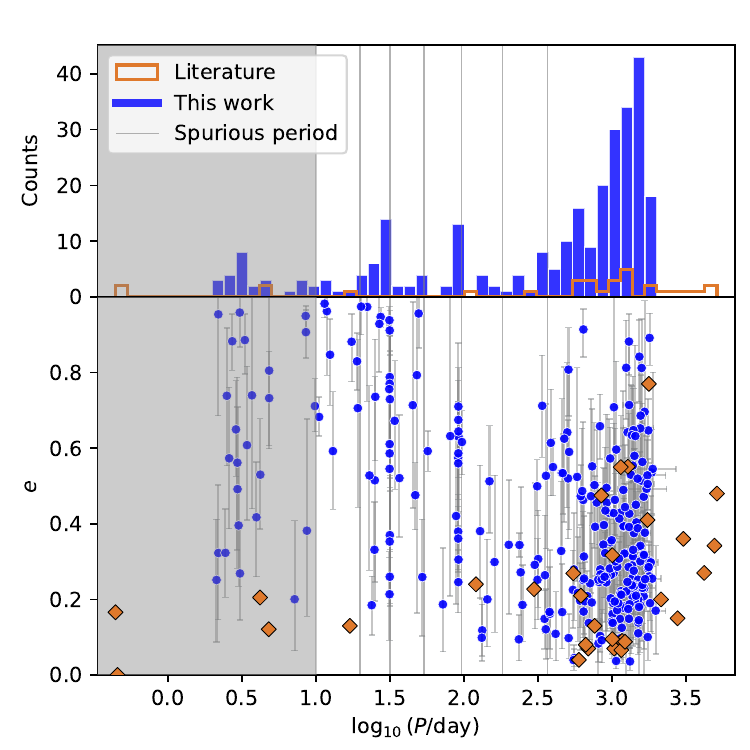}
    \caption{Eccentricity versus orbital period distribution of the BSS binary sample (blue) and from the literature (orange). The upper panel shows the distribution of the orbital period $\log_{10}(P/\mathrm{d})$, and the lower panel shows the orbital eccentricity $e$ versus $\log_{10}P$ along with their uncertainties. The grey shaded region indicates the region with periods shorter than 10\,d, which we excluded from our final catalogue of astrometric orbital solutions. The grey vertical lines mark possible spurious periods.}
    \label{fig:e_logp}
\end{figure}

Our catalogue of BSSs with accepted astrometric orbital solutions consists of 258 systems from 166 clusters and associations. Their hosting cluster's ages span from 37\,Myr (CWNU\,132) to 3.8\,Gyr (NGC\,6791), following \citet{hunt2023,hunt2024}. We refer to Appendix\,B
for a comparison with the newly published \emph{Gaia} non-single star catalogue.

Cross-matching our sample with previously reported spectroscopic BSS binaries yields twelve previously known common systems from three open clusters \citep{gosnell2015,pandey2021,linck2024,narayan2026}. Their literature and our orbital periods are compared in Fig~\ref{fig:overlap_target}. We find a mean relative difference of only 3.2\% between the astrometric and spectroscopic orbital periods. This excludes the outlier Gaia\,DR4\,3038044674449987584 (NGC\,2506\,KC\,V3), where we find a long orbital period of $1638_{-85}^{+87}$\,d, while \cite{linck2024} reported a period of 16.9 days. This is indicative of a system consisting of a close-orbit blue straggler binary in a long orbit with a tertiary. 

We assembled an overall comparison sample of 30 previously reported spectroscopic BSS binaries \citep{milliman2014, gosnell2015, leiner2019,pandey2021,vaidya2022,brady2023,vernekar2023, linck2024, MathieuPols2025,narayan2026,linck2026}, including the twelve systems in the three open clusters shown in Fig~\ref{fig:overlap_target}. 
We show the period distributions and a period -- eccentricity plot for these 30 systems and our astrometric binaries in Fig~\ref{fig:e_logp}. The figure reveals a consistent distribution for the eccentricity and period ranges. Our orbital-period distribution peaks at periods around 1000\,d, with small excesses around 30 and 90\,d. Spurious pile-ups in the periodogram are expected at periods of $365.25/P=5.8m+n$ (with $m=0$ to 5 and $n=-3$ to 5) as a result of aliasing with the 5.8 $\mathrm{yr}^{-1}$  precession frequency of Gaia \citep{holl2023}. 
These might explain the 30- and 90-d excesses. Further, we observe a deficit around a period of one year, reminiscent of the instrumental features previously identified in \emph{Gaia} DR3 astrometric orbital solutions \citep{holl2023, El-Badry2024}. The grey shaded region indicates orbital periods shorter than 10\,d, for which we consider our astrometric solutions insufficiently reliable and which are consequently excluded from our statistical analysis.


\begin{figure}
    \centering
    \includegraphics[width=0.8\linewidth]{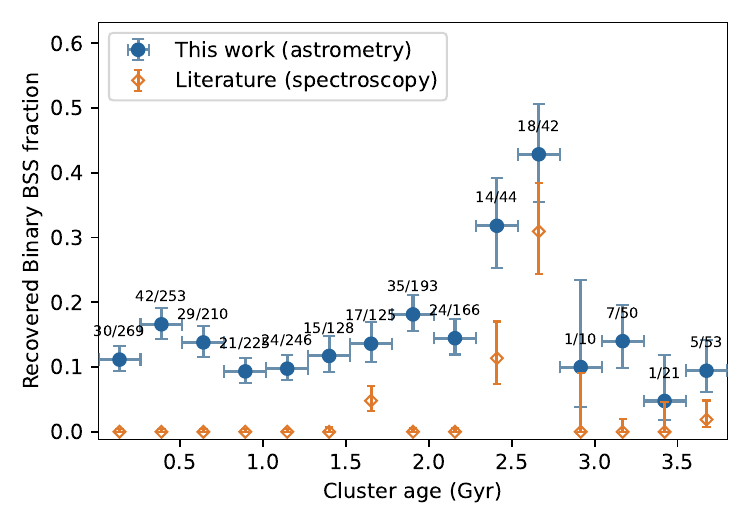}
    \caption{Observed BSS binary fraction as a function of parent cluster age from the literature (orange) and this work (blue). The numbers represent binary BSSs with respect to the total number of BSSs. The horizontal error bars indicate the width of each age bin, and the vertical error bars indicate Wilson binomial confidence intervals of 68\% \citep{wilson1927}, addressing the counting uncertainty related to the actual number of BSSs in each bin.}
    \label{fig:binary_fraction}
\end{figure}

Figure~\ref{fig:binary_fraction} shows the binary fraction among the BSSs per age bin following their host cluster age. Previous spectroscopic investigations have established high BSS binary fractions in individual open clusters \citep{mathieu2009,linck2024}, but observational constraints on their dependence on cluster age remain limited. We recover orbital solutions for approximately 10-18\% of the BSS candidates in clusters younger than 2.25\,Gyr, followed by a pronounced enhancement between 2.25 and 2.75\,Gyr, reaching $18/42\simeq43\%$. This feature is mostly contributed by five of the relatively old and nearby clusters Melotte\,66, NGC\,2243, NGC\,2506, LP\,5, and NGC\,188. We note that, compared to the younger clusters with a similar distance, older clusters are more likely to be observed with a higher fraction of BSS binaries (See Fig.~\ref{fig:distance_age_distribution}).

Compared with the previously catalogued spectroscopic population, our results substantially extend the census of BSS binaries towards younger cluster ages. Whether the observed age dependence reflects changes in the relative contributions of BSS formation channels or variations in astrometric detection efficiency remains to be investigated. Moreover, the relatively large number of highly eccentric BSS binaries in our catalogue shows possible difficulties in reproducing the observed eccentricity distribution of post-interaction binaries with conventional prescriptions for tidal circularisation and mass transfer \citep{MathieuPols2025}.

\section{Discussion and conclusions}

In this work, we offer a new catalogue containing 258 BSSs with astrometric binary orbits in open clusters. Their orbital properties were deduced from {\it Gaia\/} DR4 and show a binary fraction of roughly 15\%, which is a major increase compared to previous results based on spectroscopic searches in the literature. The fraction of BSSs is highest for the age range around 2.5\,Gyr. This finding is not related to the cluster distances (cf.\,Fig.\,\ref{fig:distance_age_distribution}). Yet, our derived binary fraction still suffers from selection effects, keeping in mind that astrometric orbits shorter than 10\,d cannot be measured and modelled carefully, even for nearby systems situated at a few hundred parsecs \citep{El-Badry2024}. 

We find a peak in the orbital period distribution around 1000\,d. Since {\it Gaia\/}'s astrometric selection function predicts good recovery rates for orbits below several hundred days \citep{Hernandez2026}, we interpret our finding as an intrinsic property of BSS binaries, where the tail towards longer-period orbits cannot be mapped well with the current DR4 data, as it is limited to 5.5\,yr. The maximum near 1000\,d is in line with the sparse spectroscopic monitoring of BSSs in the literature \citep{MathieuPols2025}.

Follow-up work based on spectroscopic monitoring of the newly found binaries will lead to high-precision masses of the companions of the BSSs. This would allow us to investigate if the companions are mainly evolved compact stars or rather other types of objects. Constructing the population properties of the companions will provide insights into the formation channel of BSSs, notably the mass transfer levels and episodes. In any case, our new catalogue with the 258 BSSs and their astrometric orbits, the lower limit found on the BSS fraction, and the ages from the host clusters offer a new guide to test population synthesis results, stellar merger predictions, and the impact of environmental conditions
\citep[e.g.,][]{Ferraro2026}.

\begin{acknowledgements}

This work has made use of data from the European Space Agency (ESA) mission
{\it Gaia} (\url{https://www.cosmos.esa.int/gaia}), processed by the {\it Gaia}
Data Processing and Analysis Consortium (DPAC,
\url{https://www.cosmos.esa.int/web/gaia/dpac/consortium}). Funding for the DPAC
has been provided by national institutions, in particular the institutions
participating in the {\it Gaia} Multilateral Agreement. 
The research leading to these results has received financial support from the Flemish Government under the long-term structural Methusalem funding program by means of the project SOUL: Stellar evolution in full glory, grant METH/24/012 at KU Leuven, Belgium, as well as from the European Research Council (ERC) under the Horizon Europe programme (Synergy Grant agreement No.101071505: 4D-STAR). While partially funded by the European Union, views and opinions expressed are, however, those of the authors only and do not necessarily reflect those of the European Union or the European Research Council. Neither the European Union nor the granting authority can be held responsible for them.
JDR and CA are supported by the BELgian federal Science Policy Office (BELSPO) through PRODEX grants for {\it Gaia}.
GL acknowledges the support of the Australian Research Council through the DECRA project DE250100773.
CA and DJF received funding from the Research Foundation Flanders (FWO) under grants 
G089422N and  G051626N.

\end{acknowledgements}

%
\bibliographystyle{aa} 
\bibliography{ref.bib} 

\begin{appendix}
\nolinenumbers
\section{Orbital fitting}
\label{sec:fitting}

As a first step, we fitted a single-star astrometric model to each target. The model comprises the standard five astrometric parameters: the positional offsets at the reference epoch, $\Delta\alpha$ and $\Delta\delta$, the parallax $\varpi$, and the proper-motion components, $\mu_{\alpha}$ and $\mu_\delta$. An additional Gaussian astrometric jitter term was introduced to account for excess scatter in the measurements not captured by observational uncertainties. The residuals and the BIC value of the single-star solution were recorded as the reference solution.

We then computed a periodogram of the along-scan astrometric measurements, accounting for the contribution of the single-star astrometric motion. Given the sampling of \emph{Gaia} observations, adopting only the peak corresponding to the global maximum in the Fourier transform may lead to an incorrect orbital solution. Therefore, the periodogram was sliced into six period intervals, and within each interval, the period corresponding to the highest periodogram power was selected as an initial estimate of the orbital period for the subsequent astrometric binary fit.

The orbital motion was modelled as a Keplerian perturbation to the standard five-parameter astrometric solution. In addition to the five astrometric parameters, the binary model introduces seven orbital parameters describing the motion of the photocentre: the orbital period, $P_{\rm orb}$, the eccentricity, $e$, the time of periastron passage, $T_0$, the angular semi-major axis of the photocentric orbit, $a_0$, the orbital inclination, $i$, the longitude of the ascending node, $\Omega$, and the argument of periastron, $\omega$.

For each candidate orbital period, an initial orbital solution was obtained using the Thiele-Innes parametrisation \citep{thiele1883, heintz1978}, defined as 

\begin{equation}
            x_{\mathrm{orb}}(t)= AX(t) + FY(t), \\
            y_{\mathrm{orb}}(t) = BX(t) + GY(t),
\end{equation}
where
\begin{equation}
    X(t) = \cos E(t) - e, \\
        Y(t) = \sqrt{1-e^2}\,\sin E(t).
\end{equation}
In these expressions, the Thiele–Innes constants \(A,B,F,G\) encode the angular semi-major axis and the geometrical orientation of the orbit. This procedure was repeated for the candidate periods extracted from the six period intervals, thereby exploring different regions of the orbital parameter space and reducing the dependence of the final solution on the initial period estimate.

To evaluate whether the inclusion of orbital motion is statistically justified, we compared the BIC of each astrometric binary solution with that of the corresponding single-star solution. The BIC penalises the introduction of additional free parameters and is defined as
\begin{equation}
\label{eq:bic}
{\rm BIC} = k\ln N - 2\ln\hat{\mathcal{L}},
\end{equation}
where $k$ is the number of free parameters, $N$ is the number of astrometric measurements, and $\hat{\mathcal{L}}$ is the maximum likelihood reached by the model. We define the improvement in BIC associated with the introduction of orbital motion as
\begin{equation}
\label{eq:delta_bic}
\Delta{\rm BIC} = {\rm BIC}_{\rm single} - {\rm BIC}_{\rm binary},
\end{equation}
such that a positive $\Delta{\rm BIC}$ indicates a statistical preference for the binary model over the single-star model. Among the competing orbital solutions for each target, the solution yielding the lowest BIC was adopted as the preliminary best-fitting model. The uncertainties of the parameters of the best-fit orbit were estimated using the Laplace approximation interval, originating from the local covariance near the fit minimum.

For targets for which no satisfactory orbital solution was obtained using the standard five-parameter astrometric model, we repeated the orbital-fitting procedure using more complex astrometric models successively. The seven-parameter model incorporates two additional parameters describing the angular acceleration in right ascension and declination, $\dot{\mu}_{\alpha*}$ and $\dot{\mu}_{\delta}$. The nine-parameter model further includes the time derivatives of these acceleration components, $\ddot{\mu}_{\alpha*}$ and $\ddot{\mu}_{\delta}$. These additional terms account for deviations from uniform proper motion, potentially arising from additional companions with orbital periods exceeding the observational baseline. For each extended astrometric model, we recomputed the periodogram and repeated the Keplerian orbital fitting using the procedure described above. The BIC was used to assess whether the introduction of additional astrometric and orbital parameters was further justified as
    \begin{equation}
  \Delta\mathrm{BIC}_{n} = \mathrm{BIC}_{n\mathrm{p}} - \mathrm{BIC}_{n\mathrm{p}+\mathrm{orb}},
  \qquad n \in \{5,7,9\},
\end{equation}
such that we distinguish improvement arising from Keplerian orbital motion from improvement arising from the additional acceleration terms.

Given the limitations imposed by the temporal sampling and scanning geometry of \emph{Gaia}, the statistically preferred solution does not necessarily correspond to the physical orbit of the system. We therefore performed additional inspections of the orbital solutions, considering the periodogram morphology, the residuals of the astrometric fit, the consistency between competing orbital solutions, and the physical plausibility of the inferred orbital parameters. Particular attention was paid to targets exhibiting multiple prominent periodogram peaks, high eccentricity, or poorly constrained orbital elements. For selected targets, additional orbital fits were performed using alternative initial periods identified through visual inspection of their periodograms.

\begin{figure*}
    \centering
    \includegraphics[width=0.75\linewidth]{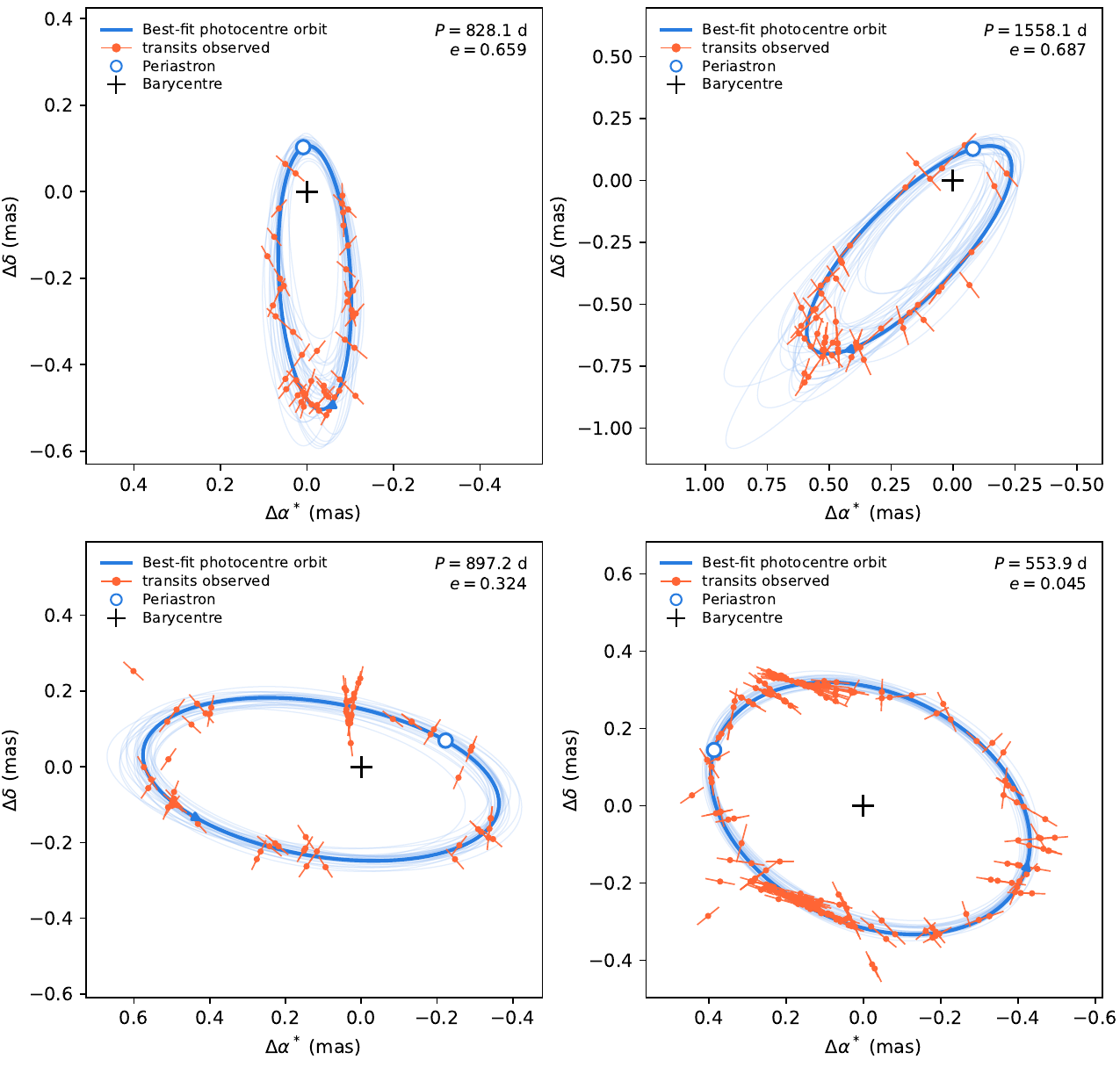}
    \caption{As Fig~\ref{fig:orbit_example}, but for: Gaia\,DR4\,3327801791214033536 in NGC\,2259 (upper left), 4103072074232393344 in Ruprecht\,171 (upper right), 6046647992325833344 in ESO\,518-3 (lower left),  1857460762964528384 in NGC\,6940 (lower right).}
    \label{fig:four_orbit}
\end{figure*}

In Fig~\ref{fig:four_orbit}, we show four more example solutions for previously unknown BSS binaries with different orbital eccentricities.

\section{Cross-match with the DR4 NSS catalog}
\label{nss_xmatch}
\begin{figure}
    \centering
    \includegraphics[width=0.8\linewidth]{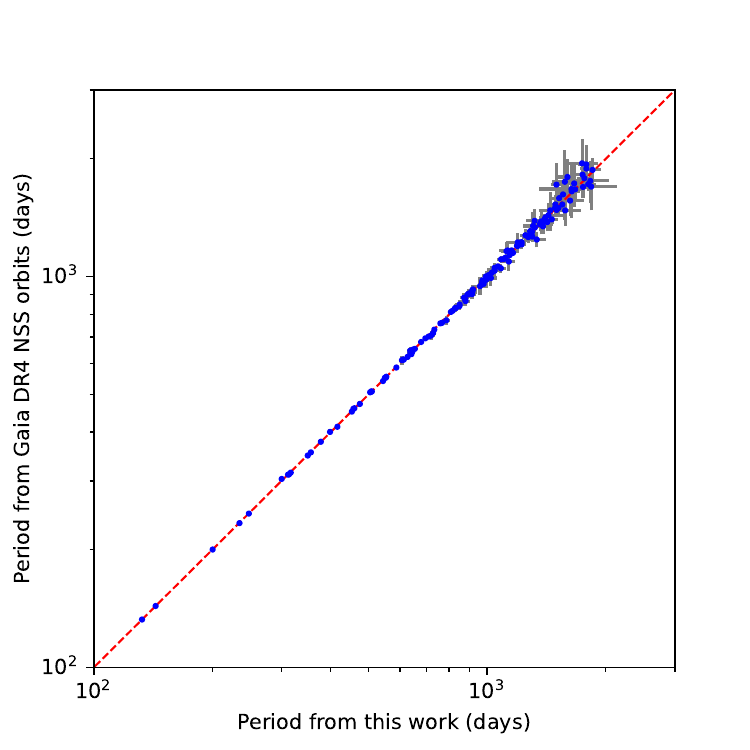}
    \caption{Period derived from this work compared to the \emph{Gaia} NSS catalogue orbital solutions, for 149 overlapping targets.}
    \label{fig:nss_comparison}
\end{figure}
We cross-matched our catalogue with the \emph{Gaia}\,DR4 non-single star (NSS) catalogue, which shows 149 objects in common. Among these are 109 BSS binary systems detected only with our method. We further compared the orbital period from the NSS catalogue as a validation for the overlapping 149 systems. As shown in Fig~\ref{fig:nss_comparison}, the mean absolute period difference between our method and the Gaia NSS pipeline orbital solution is within 1\%, illustrating the power of our method. 

\section{Age and distance distribution for parent clusters}
\label{sec:cluster_age}
\begin{figure}
    \centering
    \includegraphics[width=0.8\linewidth]{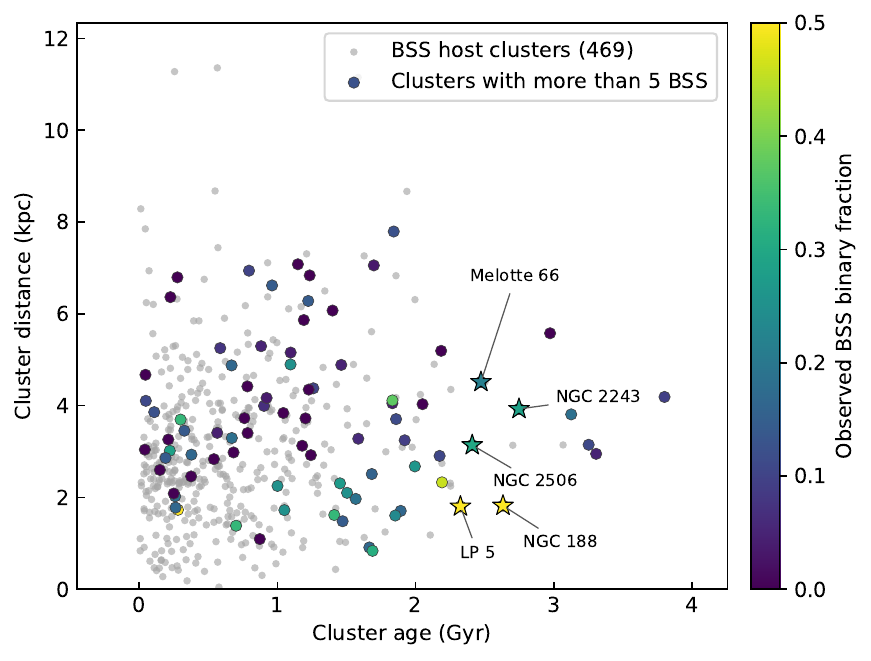}
    \caption{Distance and age distribution of the parent clusters hosting BSS binary systems in our sample. Coloured markers represent clusters with at least five BSSs, and the observed binary fraction is colour-coded. Text marks the five clusters aged $\approx 2.5$\,Gyr, representing the peak of binary fraction shown in Fig~\ref{fig:binary_fraction}.}
    \label{fig:distance_age_distribution}
\end{figure}

We demonstrate here the observed binary fraction as a function of distance and cluster age, as shown in Fig~\ref{fig:distance_age_distribution}. In general, BSSs in old and nearby open clusters tend to have a good chance of being detected with an astrometric companion.

\end{appendix}
\end{document}